\documentclass[twoside,twocolumn,9pt]{article}
\usepackage{extsizes}
\usepackage[super,sort&compress,comma]{natbib}
\usepackage[version=3]{mhchem}
\usepackage[left=1.5cm, right=1.5cm, top=1.785cm, bottom=2.0cm]{geometry}
\usepackage{balance}
\usepackage{mathptmx}
\usepackage{sectsty}
\usepackage{graphicx}
\usepackage{lastpage}
\usepackage[format=plain,justification=justified,singlelinecheck=false,font={stretch=1.125,small,sf},labelfont=bf,labelsep=space]{caption}
\usepackage{float}
\usepackage{fancyhdr}
\usepackage{fnpos}
\usepackage[english]{babel}
\addto{\captionsenglish}{%
  
}
\usepackage{array}
\usepackage{droidsans}
\usepackage{charter}
\usepackage[T1]{fontenc}
\usepackage[usenames,dvipsnames]{xcolor}
\usepackage{setspace}
\usepackage[compact]{titlesec}
\usepackage[hidelinks]{hyperref}

\usepackage{epstopdf}%

\definecolor{cream}{RGB}{222,217,201}

\usepackage{amsmath,amssymb,bm}
\usepackage{overpic}
\graphicspath{{./ScreenedFigs/}}
\DeclareMathAlphabet{\gcal}{OMS}{cmsy}{m}{n}
\newcommand{\Tr}[1]{\operatorname{Tr}\!\left\{#1\right\}}
\newcommand{\rank}{\operatorname{rank}}
\newcommand{\myT}{{\gcal T}}
\newcommand{\myG}{{\gcal G}}
\newcommand{\myP}{{\gcal P}}

\newcommand{\myC}{{\gcal C}}
\newcommand{\ve}{\varepsilon}
\newcommand{\Lfn}[1]{{\gcal L}^{(#1)}}
\newcommand{\panelcaption}[1]{\par\vspace{3pt}\centering #1\par}

\begin{document}

\pagestyle{fancy}
\thispagestyle{plain}
\fancypagestyle{plain}{
\renewcommand{\headrulewidth}{0pt}
}

\makeFNbottom
\makeatletter
\renewcommand\LARGE{\@setfontsize\LARGE{15pt}{17}}
\renewcommand\Large{\@setfontsize\Large{12pt}{14}}
\renewcommand\large{\@setfontsize\large{10pt}{12}}
\renewcommand\footnotesize{\@setfontsize\footnotesize{7pt}{10}}
\makeatother

\renewcommand{\thefootnote}{\fnsymbol{footnote}}
\renewcommand\footnoterule{\vspace*{1pt}%
\color{cream}\hrule width 3.5in height 0.4pt \color{black}\vspace*{5pt}}
\setcounter{secnumdepth}{5}

\makeatletter
\renewcommand\@biblabel[1]{#1}
\renewcommand\@makefntext[1]%
{\noindent\makebox[0pt][r]{\@thefnmark\,}#1}
\makeatother
\renewcommand{\figurename}{\small{Fig.}~}
\sectionfont{\sffamily\Large}
\subsectionfont{\normalsize}
\subsubsectionfont{\bf}
\setstretch{1.125} %
\setlength{\skip\footins}{0.8cm}
\setlength{\footnotesep}{0.25cm}
\setlength{\jot}{10pt}
\titlespacing*{\section}{0pt}{4pt}{4pt}
\titlespacing*{\subsection}{0pt}{15pt}{1pt}

\fancyfoot{}
\fancyfoot[C]{\footnotesize{\sffamily{\thepage}}}
\fancyhead{}
\renewcommand{\headrulewidth}{0pt}
\renewcommand{\footrulewidth}{0pt}
\setlength{\arrayrulewidth}{1pt}
\setlength{\columnsep}{6.5mm}
\setlength\bibsep{1pt}

\makeatletter
\newlength{\figrulesep}
\setlength{\figrulesep}{0.5\textfloatsep}

\newcommand{\topfigrule}{\vspace*{-1pt}%
\noindent{\color{cream}\rule[-\figrulesep]{\columnwidth}{1.5pt}} }

\newcommand{\botfigrule}{\vspace*{-2pt}%
\noindent{\color{cream}\rule[\figrulesep]{\columnwidth}{1.5pt}} }

\newcommand{\dblfigrule}{\vspace*{-1pt}%
\noindent{\color{cream}\rule[-\figrulesep]{\textwidth}{1.5pt}} }

\makeatother

\twocolumn[
  \begin{@twocolumnfalse}
\sffamily
\begin{center}
{\LARGE\textbf{Scanning Thermopower as a Quantum Transport Interferogram}\par}
\vspace{0.4cm}
{\large Helen Jilek\textit{$^{a}$} and Justin P.\ Bergfield$^{\ast}$\textit{$^{a}$}\par}
\vspace{0.4cm}
\begin{minipage}{0.86\textwidth}
\normalsize
Scanning-probe images of microscopic objects depend not only on quantum coherence and symmetry, but also on the observable used to image them. Using many-body theory, we express transport through an interacting system in terms of Dyson transitions and show how contact geometry controls interference between their contributions. Because conductance and thermopower probe different energy moments of the same transmission spectrum, changes in how these contributions interfere
can alter the thermopower image while leaving the
conductance pattern nearly unchanged.
Many-body calculations for ethylene and benzene on Au(111) demonstrate how contact symmetry and the relative contributions of different transport channels affect thermopower images.
Scanning thermopower can thus act as a quantum-transport
interferogram, making visible interference-induced changes in the
transmission spectrum that tunneling images can miss.
\end{minipage}
\end{center}

 \end{@twocolumnfalse} \vspace{0.6cm}

  ]

\renewcommand*\rmdefault{bch}\normalfont\upshape
\rmfamily
\section*{}
\vspace{-1cm}

\footnotetext{\textit{$^{a}$~Department of Physics, Illinois State University, Normal, IL 61790, USA. E-mail: jpbergf@ilstu.edu}}

\footnotetext{\dag~Electronic Supplementary Information (ESI), appended after the main text: molecular Hamiltonian and image screening, Au(111) substrate coupling and calibration, electrode-coherence controls, ethylene contact diagnostics, scanning-probe coupling, and the direct probe--substrate tunneling model including the $z_c$ sensitivity test.}

\section{Introduction}
In general, a scanning-probe image of a nanoscale object is a map of a chosen
response, not of the object itself.  Quantum coherence and symmetry may
affect different responses in different ways, highlighting or obscuring
aspects of the same system.  We focus here on electronic transport,
where the current arises from coherent propagation through the
{\em junction} as a whole, the composite open quantum system formed by
the object and electrodes.
A transport image therefore contains not only information about the object's electronic structure but also about the contacts.

Scanning tunneling microscopy (STM) provides the familiar
electrical example, 
where maps of tunneling current or differential conductance can spatially resolve
adsorbed molecules and are often
interpreted in terms of molecular orbitals.\cite{Repp05,Gross11,Tersoff85}
Such an interpretation, however, is necessarily tied to the theory used
to describe the response.
In an interacting system, electron-addition and -removal
involve transitions between many-body states, whose associated
one-electron amplitudes need not correspond to individual
molecular orbitals.\cite{ortiz2020dyson,diaz2019dyson,
mignolet2013imaging,kumar2025multireference,
bergfield2011novel,duffy1994assessment,krylov2020orbitals}

Thermopower provides a complementary probe of the same junction by
measuring the coupling between heat and charge
transport.
\cite{Paulsson03b, Dubi09c}
Under open-circuit conditions, a temperature difference drives a
thermoelectric current that is balanced by an induced thermovoltage,
whose ratio to the temperature difference defines the thermopower.
In linear
response, conductance and thermopower probe different energy moments of
the same transmission spectrum: conductance measures the thermally
transmitted spectral weight, whereas thermopower measures the displacement
of its spectral centroid from the chemical potential.  This distinction
suggests that effects such as quantum interference, which can redistribute
spectral weight in energy without a comparable change in its total, can
be strongly expressed in one observable while remaining weakly expressed
in the other.

This distinction is particularly interesting in single-molecule junctions,
where thermopower is known to depend sensitively on junction
structure\cite{evangeli2013engineering,baheti2008probing,
malen2009identifying,malen2010fundamentals,reddy2007thermoelectricity}
and quantum interference effects.\cite{Finch09,bergfield2009thermoelectric,
bergfield2025quantum,bergfield2025nand,vanderPoel2024Mechanoelectric}
Single-molecule measurements have established thermopower as an
experimentally accessible junction
observable,\cite{reddy2007thermoelectricity,Widawsky2012,
rincon2016thermopower,Lee12b}
while, separately, scanning thermoelectric and Seebeck microscopies
have demonstrated nanometer- and atomic-scale spatial thermopower
contrast.\cite{Lee12,Park2013,Kim2022_thermopower}
Related theory has shown that scanning thermoelectric probes can resolve
coherent effects in the local temperature and voltage of a
junction.\cite{bergfield2013maxwell,bergfield2014voltage,inui2018fourier}
This raises the central question of this work: what information about
junction transport, and in particular quantum interference, is carried
by a thermopower image beyond that contained in the corresponding
electrical image?

To answer this question, we use many-body molecular Dyson-equation
(MDE) theory\cite{bergfield2009many} to express the junction
Green's function exactly in terms of the interacting molecular
propagator and electrode dressing. We show that Dyson orbitals
associated with electron-addition and -removal transitions
are the fundamental building blocks of this exact
junction description. A contact-mode decomposition then identifies
which transport contributions interfere and which add in probability.
As the probe scans a molecule, the relative amplitudes
and phases of these contributions change, modifying both
the magnitude and energy dependence of the junction's
transport response. Since conductance and thermopower probe
different energy moments, we expect these changes to produce
distinct spatial signatures in the two observables.

We calculate scanning conductance and thermopower images for ethylene and benzene in several substrate contact configurations on Au(111) to explore these effects.
Despite their very different
many-body spectra, both systems show that thermopower can reveal
information that is weakly expressed or largely obscured in the
corresponding conductance images.
We find that scanning thermopower can act as a quantum-transport
interferogram, converting interference-induced reshaping of
transmission into spatial contrast.

\section{Theory}

We investigate %
electronic transport through an interacting nanoscale system coupled to two macroscopic electrodes, a substrate and a scanning probe.
We focus on single-molecule junctions, where transport
through small organic molecules is often predominantly elastic, with
vibrational signatures appearing as comparatively small corrections
to the transport. %
\cite{PhysRevB.72.201101,REED200846,PhysRevLett.88.216803,Hihath2008NL}

In this regime, the current into the probe takes the Landauer form
\cite{datta1997electronic,PhysRevB.44.6329,
Meir92,bergfield2009many}
\begin{equation}
I_{\rm P}(\vec r)
=
-\frac{e}{h}\int dE\,
\myT(\vec r,E)
\left[f_S(E)-f_P(E)\right],
\label{eq:current_general}
\end{equation}
where $e>0$ is the elementary charge,
$f_\alpha(E)=
[\exp((E-\mu_\alpha)/k_BT_\alpha)+1]^{-1}$
is the Fermi--Dirac distribution of electrode $\alpha$ at temperature
$T_\alpha$ and chemical potential $\mu_\alpha$, and
$\myT(\vec r,E)$ is the substrate ($S$) to probe ($P$) transmission
function with the probe apex at $\vec r$.
Elastic transport does {\em not} imply weak electron--electron
interactions or require an effective single-particle description.
All many-body information relevant to the elastic charge and
thermoelectric response enters through $\myT(\vec r,E)$; what is
neglected are processes that leave energy behind as additional
molecular or environmental excitations.

For the voltage difference $V=V_S-V_P$, with
$\mu_S-\mu_P=-eV$, and temperature difference
$\Delta T=T_S-T_P$, the local conductance and thermopower are
\begin{align}
G(\vec r)
&=
\left.
\frac{\partial I_{\rm P}}{\partial V}
\right|_{\Delta T=0},
\\
S(\vec r)
&=
-\left.
\frac{V}{\Delta T}
\right|_{I_{\rm P}=0}.
\label{eq:GS_def}
\end{align}
In linear response we expand about the common equilibrium state
$(\mu_0,T_0)$, with
$f_0(E)=[\exp((E-\mu_0)/k_BT_0)+1]^{-1}$.
The conductance and thermopower may then be
written\cite{sivan1986multichannel,butcher1990thermal}
\begin{align}
G(\vec r)
&=
e^2\Lfn{0}(\vec r),
\label{eq:G_linear}
\\
S(\vec r)
&=
-\frac{1}{eT_0}
\frac{\Lfn{1}(\vec r)}
{\Lfn{0}(\vec r)},
\label{eq:S_linear}
\end{align}
where the Onsager functions are
\begin{equation}
\Lfn{\nu}(\vec r)
=
\frac{1}{h}
\int dE\,
(E-\mu_0)^\nu
\myT(\vec r,E)
\left(-\frac{\partial f_0}{\partial E}\right).
\label{eq:Onsager}
\end{equation}
Using nonequilibrium Green's function (NEGF) theory, the elastic
transmission through the junction may be written
\cite{Meir92,bergfield2009many}
\begin{equation}
\myT(\vec r,E)
=
\Tr{
\Gamma_P(\vec r,E)\,
\myG(E)\,
\Gamma_S(E)\,
\myG^\dagger(E)
},
\label{eq:T_NEGF}
\end{equation}
where $\Gamma_P$ and $\Gamma_S$ are the probe and substrate
tunneling-width matrices and $\myG$ is the retarded Green's function
of the interacting junction.  The transmission is therefore determined
jointly by propagation through the interacting junction and by the
manner in which the probe and substrate couple to it.

Equations~\eqref{eq:G_linear}--\eqref{eq:Onsager} make a central distinction of this work explicit; the
conductance is set by the thermally transmitted spectral weight,
$\Lfn{0}$, and the thermopower by its normalized first moment about the
chemical potential,
$\Lfn{1}/\Lfn{0}$.\cite{mahan1996,guo2013single,bergfield2009thermoelectric}
Since $-\partial f_0/\partial E$ is even about $\mu_0$, the component of
$\myT(\vec r,E)$ that is even about the chemical potential contributes
to $\Lfn{0}$ but not to $\Lfn{1}$, whereas the odd component contributes
to $\Lfn{1}$ but not to $\Lfn{0}$.
Conductance and thermopower
therefore extract different spectral information from the same
transmission function.

Within
the many-body MDE theory of
transport,\cite{bergfield2009many}
the junction Green's function can be written exactly as
\begin{equation}
\myG(E)
=
\left[
\myG_{\rm mol}^{-1}(E)
-
\Sigma_{\rm T}(E)
-
\Delta\Sigma_{\rm C}(E)
\right]^{-1}.
\label{eq:MDE}
\end{equation}
Here $\Sigma_{\rm T}=\Sigma_{\rm T}^{P}+\Sigma_{\rm T}^{S}$ is the
tunneling self-energy,
$\Gamma_\alpha=i(\Sigma_{\rm T}^{\alpha}
-\Sigma_{\rm T}^{\alpha\dagger})$ is the corresponding level-width
matrix, and
$\Delta\Sigma_{\rm C}
=
\Sigma_{\rm C}-\Sigma_{\rm C}^{(0)}$
is the \emph{change} in the Coulomb self-energy induced by finite
coupling to the electrodes.\cite{bergfield2009many}

The molecular Green's function
is
defined in the weak-coupling limit,
$\Sigma_{\rm T}\rightarrow0^+$, as
\begin{equation}
\myG_{\rm mol}(E)
=
\left[
E{\bf 1}
-
H_{\rm mol}^{(1)}
-
\Sigma_{\rm C}^{(0)}(E)
\right]^{-1},
\label{eq:Gmol}
\end{equation}
where the molecular Hamiltonian
$\hat H_{\rm mol}
=
\hat H_{\rm mol}^{(1)}
+
\hat H_{\rm mol}^{(2)}$
has been separated into one-body and interaction parts.
In this limit, the molecular eigenstates and transition amplitudes are
those of the interacting molecular Hamiltonian in the absence of
tunneling broadening, while their equilibrium statistical weights are
fixed by detailed balance with the weakly coupled electrodes.
The Coulomb self-energy
$\Sigma_{\rm C}^{(0)}$ contains the dynamical intramolecular
many-body correlations of this nearly isolated molecular system.
MDE theory therefore separates the intrinsic many-body addition-removal
structure contained in $\myG_{\rm mol}$ from the electrode dressing
introduced by $\Sigma_{\rm T}$ and $\Delta\Sigma_{\rm C}$.

With the molecular propagator isolated, the substrate and probe electrodes enter through their associated
tunneling self-energies and tunneling-width matrices.  For electrode
$\alpha$,
\begin{equation}
\Gamma_\alpha(E)
=
2\pi\,
\tau_\alpha
\rho_\alpha(E)
\tau_\alpha^\dagger ,
\label{eq:Gamma_alpha}
\end{equation}
where $\rho_\alpha(E)$ is the electrode surface spectral-density
matrix and $\tau_\alpha$ couples the retained electrode degrees of
freedom to the molecular basis.  Since $\Gamma_\alpha$ is Hermitian
and positive semidefinite, we may write
$\Gamma_\alpha=\gamma_\alpha^\dagger\gamma_\alpha$, with
$\gamma_\alpha=\sqrt{2\pi}\rho_\alpha^{1/2}\tau_\alpha^\dagger$.
Resolving $\gamma_\alpha$ into its independent electrode modes gives\cite{bergfield2011number, Bergfield2012}
\begin{equation}
\Gamma_\alpha(E)
=
\sum_{m=1}^{r_\alpha}
\gamma_{\alpha m}^\dagger(E)
\gamma_{\alpha m}(E),
\label{eq:Gamma_modes}
\end{equation}
where
$r_\alpha=\rank\Gamma_\alpha
=\rank[\rho_\alpha^{1/2}\tau_\alpha^\dagger]$
is the number of independent electrode modes coupled to the relevant
molecular subspace.

Each $\gamma_{\alpha m}$ specifies the coherent molecular
superposition addressed by one such electrode mode, which we refer
to as a transport aperture.  Thus the number of apertures and their
molecular composition are distinct properties of a contact:
$r_\alpha$ counts the independent modes, while
$\gamma_{\alpha m}$ specifies the amplitudes combined coherently
within each one.
Such contact-selected coherent superpositions can qualitatively alter
the transport response, including suppressing Coulomb-blockade
resonances when multiple molecular orbitals couple coherently to a
common electrode mode.\cite{bergfield2010coherent}
Correspondingly, the number of nonzero junction transmission channels
is bounded by
$\rank(\Gamma_P^{1/2}\myG\Gamma_S^{1/2})
\leq\min\{\rank\Gamma_P,\rank\Gamma_S\}$.\cite{bergfield2011number,Bergfield2012}

For metallic electrodes, $\rho_\alpha(E)$ is often smooth in energy
over the thermal window, but this does not imply locality in real
space.  Off-diagonal elements of the surface spectral density retain
coherent propagation between spatially separated electrode orbitals,
while $\tau_\alpha$ filters those amplitudes according to contact
geometry, orbital orientation, and tunneling distance.  The
resulting picture is therefore one in which
the molecule supplies
the interacting propagation spectrum, while the contacts determine
which molecular superpositions are launched and collected.

\subsection{Dyson-Orbital Decomposition of Coherent Transport}

A key advantage of MDE theory is that the interacting molecular
propagator remains the fundamental building block of the exact
junction Green's function, allowing features of the junction response
to be related directly to molecular transitions.
This is evident in the Lehmann representation of $\myG_{\rm mol}$,
whose pole residues are thermally weighted outer products of
Dyson transition amplitudes.

Let $|\Psi_\nu\rangle$ and $|\Psi_{\nu'}\rangle$ be exact
eigenstates of $\hat H_{\rm mol}$ differing by one electron, and
label the corresponding transition by $\lambda=(\nu,\nu')$, with
transition energy
$\varepsilon_\lambda=E_{\nu'}-E_\nu$.  The molecular Green's
function may then be written\cite{bergfield2009many}
\begin{equation}
\left[\myG_{\rm mol}(E)\right]_{ij}
=
\sum_\lambda
w_\lambda
\frac{
\phi^D_\lambda(i)
\left[\phi^D_\lambda(j)\right]^*
}{
E-\varepsilon_\lambda+i0^+
},
\label{eq:Gmol_Dyson}
\end{equation}
where
$w_\lambda=\myP(\nu)+\myP(\nu')$
is the statistical weight associated with the two many-body states
connected by transition $\lambda$, and
\begin{equation}
\phi^D_\lambda(i)
=
\left\langle
\Psi_\nu
\left|
\hat d_{i\sigma_\lambda}
\right|
\Psi_{\nu'}
\right\rangle
\label{eq:Dyson_amp}
\end{equation}
is the corresponding many-body Dyson transition amplitude.  In
linear response, the state probabilities $\myP(\nu)$ are given by
their equilibrium grand-canonical values.\cite{bergfield2009many}
The natural molecular objects for describing transport in this
theory are therefore not single-particle orbitals, but
electron-addition and -removal transitions between
many-body molecular states.

In a one-electron basis
$\{\chi_i(\vec r)\}$,
the
corresponding real-space Dyson orbital is
\begin{equation}
\varphi_\lambda^D(\vec r)
=
\sum_i
\chi_i(\vec r)\phi_\lambda^D(i).
\label{eq:Dyson_realspace}
\end{equation}
The poles $\varepsilon_\lambda$ are the electron-addition and -removal energies of the interacting molecule, while the
Dyson amplitudes connect the corresponding many-body states.  Only
in the appropriate independent-particle or single-determinant limit
do these objects reduce to ordinary molecular orbitals.
\cite{morrison1992extended,  ortiz2003quasiparticle,ortiz2020dyson}

The contact-mode decomposition introduced above determines which of
these molecular transitions enter a common coherent transport
amplitude.  Substituting Eq.~\eqref{eq:Gamma_modes} into
Eq.~\eqref{eq:T_NEGF} gives
\begin{equation}
\myT(\vec r,E)
=
\sum_{m,m'}
\left|
t_{mm'}(\vec r,E)
\right|^2 ,
\label{eq:T_modes}
\end{equation}
with mode-resolved amplitudes
\begin{equation}
t_{mm'}(\vec r,E)
=
\gamma_m^P(\vec r,E)\,
\myG(E)\,
\left[
\gamma_{m'}^S(E)
\right]^\dagger .
\label{eq:t_exact}
\end{equation}
This equation
shows how the interacting molecular
propagator is sampled by the contact apertures.  For a fixed electrode-mode pair $(m,m')$, propagation through the
junction is a single coherent quantum amplitude, while distinct mode
pairs terminating in orthogonal electrode states add in probability.
This
separation follows from quantum distinguishability and does not
invoke dephasing.  For the spin-conserving junctions considered
here, orthogonal spin sectors likewise add in the spin-summed
transmission, while molecular transitions within a common spin
sector may interfere.

In the elastic-cotunneling regime, electrode-induced corrections to
the molecular Coulomb self-energy may be neglected, so that
$\Delta\Sigma_{\rm C}\simeq0$ and the junction Green's function reduces to
\begin{equation}
\myG(E)
=
\left[
\myG_{\rm mol}^{-1}(E)
-
\Sigma_{\rm T}(E)
\right]^{-1}.
\label{eq:G_elastic}
\end{equation}
The complete interacting many-body spectrum of the isolated molecule is
retained through $\myG_{\rm mol}$, while the electrodes shift, broaden,
and mix that spectrum through $\Sigma_{\rm T}$.  Equation~\eqref{eq:G_elastic}
is not an expansion in the electrode coupling: the electrode dressing is
retained to all orders in $\Sigma_{\rm T}$, while the electrode-induced
correction $\Delta\Sigma_{\rm C}$ to the Coulomb self-energy is
omitted.\cite{bergfield2009many}

To expose the Dyson-channel structure analytically, we further consider
the weak-broadening limit, $\myG\simeq\myG_{\rm mol}$, in which the
electrode-induced resonance widths are small throughout the thermal
window compared with the detuning from the relevant molecular
electron-addition and -removal poles.  Substitution of
Eq.~\eqref{eq:Gmol_Dyson} into Eq.~\eqref{eq:t_exact} then gives

\begin{equation}
t_{mm'}(\vec r,E)
\simeq
\sum_\lambda
\frac{
w_\lambda
A^P_{m\lambda}(\vec r)
\left[
A^S_{m'\lambda}
\right]^*
}{
E-\varepsilon_\lambda+i0^+
},
\label{eq:t_Dyson}
\end{equation}
where
\begin{equation}
A^\alpha_{m\lambda}
=
\gamma_m^\alpha\phi_\lambda^D
\label{eq:Adef}
\end{equation}
is the contact-projected Dyson amplitude.
Equation~\eqref{eq:t_Dyson} expresses each coherent transport amplitude as a sum over contact-projected Dyson transitions. MDE theory identifies the many-body molecular contributions, while the contact-mode decomposition determines which of them can interfere within a common transport amplitude.

\subsection{Interferometric Content of Scanning Thermopower}
\label{sec:interferometry}

\begin{figure*}[tb]
    \centering
    \begin{minipage}[b]{0.46\textwidth}
        \centering
        \includegraphics[width=\linewidth]{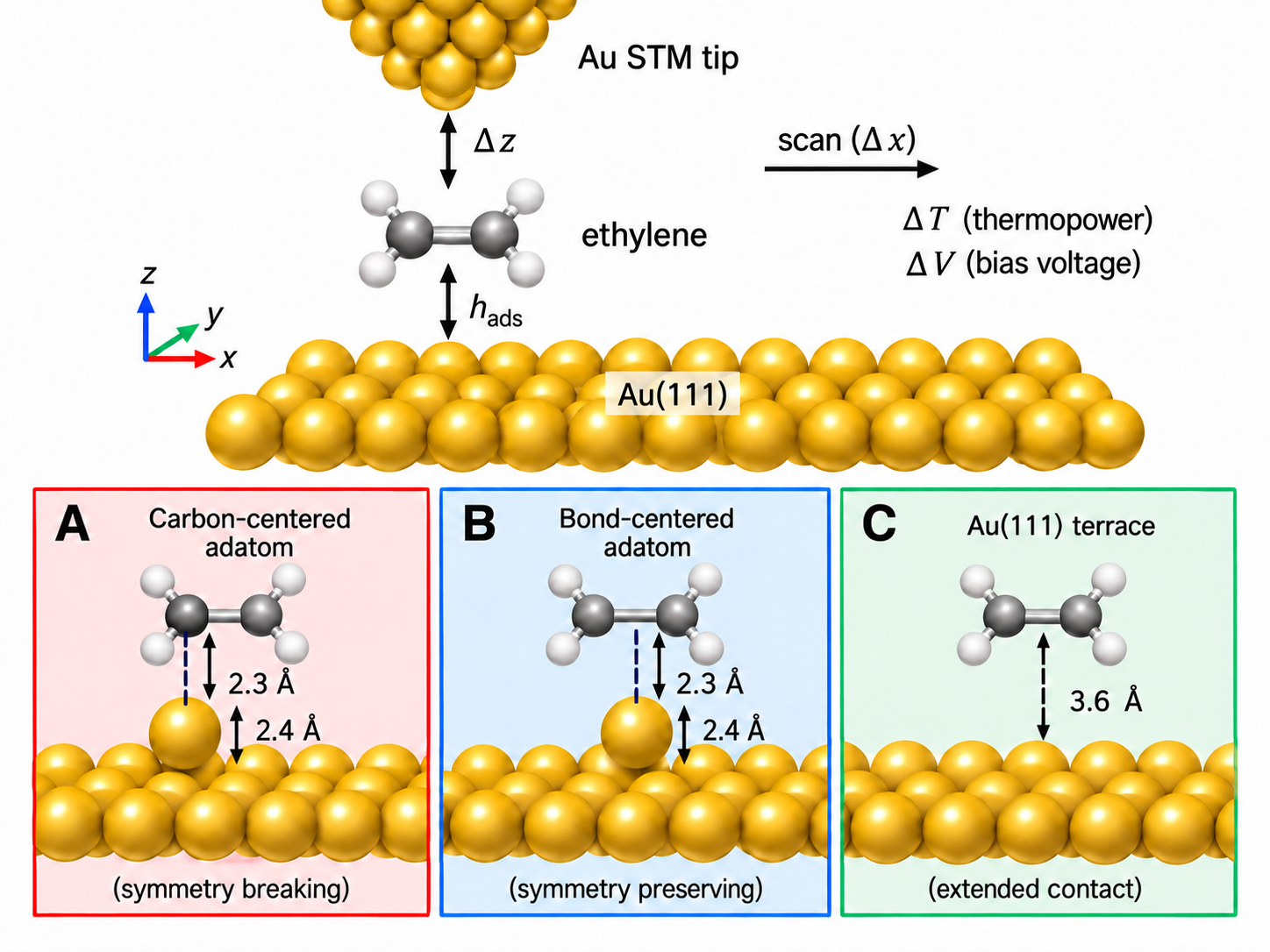}
        \par\vspace{.26in}
        \panelcaption{(a) Junction schematics}
    \end{minipage}
    \hfill
    \begin{minipage}[b]{0.51\textwidth}
        \centering
        \includegraphics[width=\linewidth]{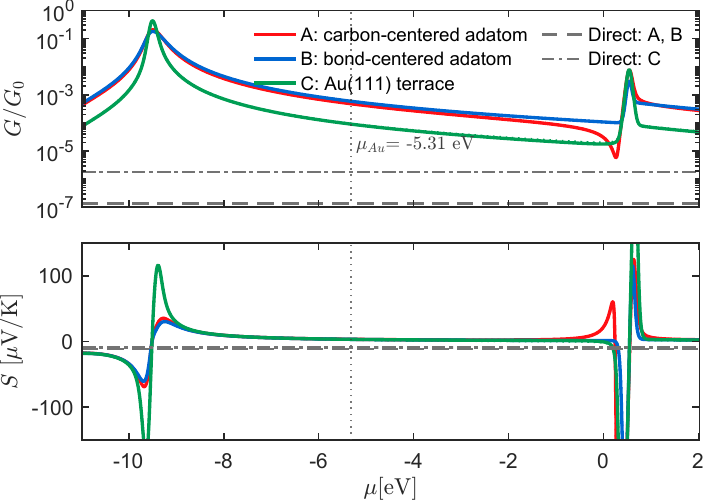}
        \par\vspace{4pt}
        \panelcaption{(b) Junction transport}
    \end{minipage}
\caption{%
Scanning thermopower geometry and calculated many-body transport
spectrum of three different ethylene junctions.
(\textbf{a}) Scanning Au probe and three substrate contacts:
a carbon-centered Au adatom (A), the same adatom beneath the C--C
midpoint (B), and the pristine Au(111) terrace (C).
Contacts A and B have identical vertical geometry and differ
only in the lateral position of the adatom.
(\textbf{b}) MDE-calculated conductance and thermopower as the molecular level alignment is varied, plotted on a vacuum-referenced chemical-potential axis $\mu$, with the probe
fixed above carbon C1, directly above the adatom in contact A.
Colored curves show the molecular and total responses for contacts A--C, which nearly coincide over most of the plotted range. Gray dashed and dash-dotted lines show the direct tunneling contributions for the adatom and terrace contacts, respectively.
At each alignment, the many-body populations and related transport functions are recalculated. Direct tunneling terms are evaluated at $\mu_{\rm Au}=-5.31$~eV (vertical dotted line).
Calculations use $\eta=1/2$, $T_0=300$~K, $G_0=2e^2/h$,
and the probe--molecule separation $\Delta z=4$~\AA{}.}
 \label{fig:ethylene_spectra}
\end{figure*}

The Dyson decomposition clarifies how molecular transitions contribute to interference in transport.
In the weak-broadening limit, the
transmission follows directly from Eq.~\eqref{eq:t_Dyson},
giving
\begin{equation}
\myT(\vec r,E)
\simeq
\sum_{m,m'}
\left|
\sum_\lambda
\frac{
w_\lambda
A^P_{m\lambda}(\vec r)
\left[
A^S_{m'\lambda}
\right]^*
}{
E-\varepsilon_\lambda+i0^+
}
\right|^2 .
\label{eq:T_Dyson}
\end{equation}
The inner sum combines Dyson-transition contributions coherently
within each electrode-mode pair, while the outer sum adds the
corresponding transmission probabilities over distinct mode pairs.
Expanding the modulus squared gives nonnegative diagonal
contributions from individual Dyson transitions and interference
cross terms containing their relative phases.

Scanning the probe changes more than the magnitude of the
transmission. Through $A^P_{m\lambda}(\vec r)$, it changes the
relative amplitudes and phases with which Dyson transitions
contribute to transport and, consequently, the energy dependence
of $\myT(\vec r,E)$ across the thermal window.
The importance of this
spectral redistribution can be understood
by introducing the
normalized transport distribution
\begin{equation}
p_{\vec r}(E)
=
\frac{1}{h}
\frac{
\myT(\vec r,E)
}{
\Lfn{0}(\vec r)
}
\left(
-\frac{\partial f_0}{\partial E}
\right).
\label{eq:p_transport}
\end{equation}
The denominator
is
the
thermally transmitted spectral weight that determines the
conductance, 
while the thermopower is proportional to the displacement
of the spectral average from $\mu_0$,
\begin{equation}
S(\vec r)
=
-\frac{1}{eT_0}
\left\langle
E-\mu_0
\right\rangle_{p_{\vec r}} .
\label{eq:S_centroid}
\end{equation}
Quantum interference can reshape the transmission spectrum,
shifting its spectral centroid without substantially changing
the total transmitted weight.\cite{Sautet88,
solomon2008understanding,markussen2010relation,
evers2020advances,lambert2015basic,bergfield2013forty}
Thermopower therefore probes interference-induced spectral
reshaping rather than simply amplifying the electrical response.

A minimal two-transition model illustrates the point. %
Consider one removal transition at $\varepsilon_H<\mu_0$ and one
addition transition at $\varepsilon_L>\mu_0$, representing, for
example, the nearest molecular resonances.
\cite{barr2013transmission,bergfield2011novel}
For a fixed electrode-mode pair,
Eq.~\eqref{eq:t_Dyson} reduces to
\begin{equation}
t(\vec r,E)
\simeq
\frac{a_H(\vec r)}
     {E-\varepsilon_H}
+
\frac{a_L(\vec r)}
     {E-\varepsilon_L},
\label{eq:t_twochannel}
\end{equation}
where
$a_\lambda(\vec r)
=
w_\lambda A^P_\lambda(\vec r)
[A^S_\lambda]^*$
is the thermally weighted, contact-projected residue of transition
$\lambda$.
Between the resonances, the two denominators in Eq.~\eqref{eq:t_twochannel} have opposite signs. For real residues of the same sign, the two contributions therefore cancel at an intermediate energy, producing a zero of the mode-pair amplitude in the ideal two-pole limit. For residues of opposite sign, the contributions instead add constructively between the resonances. The familiar orbital sign rule is recovered in the noninteracting limit, where the relevant Dyson amplitudes reduce to single-particle frontier-orbital amplitudes.\cite{markussen2010relation, Yoshizawa2008}

The same model shows that the transmission magnitude
and its particle--hole asymmetry, and therefore the thermopower,
need not track one another. For symmetric removal and addition
poles, $\varepsilon_{H,L}=\mu_0\mp\Delta$,
\begin{equation}
t(\mu_0)
=
\frac{a_H-a_L}{\Delta},
\qquad
\left.
\frac{\partial t}{\partial E}
\right|_{\mu_0}
=
-\frac{a_H+a_L}{\Delta^2}.
\label{eq:twochannel_center}
\end{equation}
The value and energy derivative of the coherent amplitude
therefore depend on different combinations of the same residues.
Since $\partial_E|t|^2=2\,{\rm Re}[t^*\partial_E t]$,
changes in contact geometry or probe position can leave
the transmission near $\mu_0$ nearly unchanged while
substantially altering its spectral slope.
In the smooth-spectrum limit, this difference enters the
thermopower through the Mott relation,
$S\simeq-(\pi^2 k_B^2 T_0/3e)
\left.\partial_E\ln\myT\right|_{\mu_0}$.
The full moment formulation remains valid when a transmission
minimum or other sharp structure lies within the thermal window.

\section{Results and Discussion}
\label{sec:results}

We consider scanning-probe images of ethylene and benzene
physisorbed on Au(111), with an Au tip as the scanning electrode.
For these molecules, we use $\pi$-electron effective
field theory ($\pi$-EFT), in which the effects of the $\sigma$ and
core electrons enter through renormalized parameters of the
interacting $\pi$-electron Hamiltonian.\cite{barr2012effective}
In a localized $\pi$-orbital basis, the molecular Hamiltonian
takes the form\cite{pariser1953semi,pariser1953semiII,pople1953electron}
\begin{align}
\hat H_{\rm mol}
={}&
\sum_{n,\sigma}
\ve_{n\sigma}\hat\rho_{n\sigma}
-
\sum_{\langle n,m\rangle,\sigma}
\left(
t_{nm}\hat d^\dagger_{n\sigma}\hat d_{m\sigma}
+
{\rm H.c.}
\right)
\nonumber\\
&+
\frac{1}{2}
\sum_{nm}
U_{nm}\hat q_n\hat q_m ,
\label{eq:Hmol}
\end{align}
where $\hat d^\dagger_{n\sigma}$ creates an electron of spin
$\sigma$ in $\pi$ orbital $n$,
$\hat\rho_{n\sigma}=\hat d^\dagger_{n\sigma}\hat d_{n\sigma}$,
and $\hat q_n=\sum_\sigma\hat\rho_{n\sigma}-1$.
Both molecules use the parameters of
Ref.~\citenum{barr2012effective}: $t=2.70~{\rm eV}$,
$U_{nn}=9.69~{\rm eV}$, effective dielectric constant
$\epsilon=1.56$, and $\pi$-orbital quadrupole moment
$Q=-0.65\,e\,\text{\AA}^2$.
Substrate screening is included via an image-multipole
expansion,\cite{barr2012effective} using the flat terrace
geometry as a common reference, with the molecular plane
$3.6~\text{\AA}$ above the outermost Au(111) nuclear plane
and the planar image surface\cite{lang1973theory}
$1.36~\text{\AA}$ above that plane.
The screened Hamiltonian is held fixed across contact
geometries, so that changes in molecular transport reflect
differences in substrate coupling rather than molecular
screening. We diagonalize this Hamiltonian exactly in the
interacting $\pi$-electron Fock space and evaluate
molecule-mediated transport in the elastic-cotunneling
approximation using Eq.~\eqref{eq:G_elastic}.
The weak-broadening Dyson-channel expressions are used only
to interpret the numerical results.

The substrate coupling is constructed from the Au geometry,
\begin{equation}
\Gamma_S
=
C_S W^\dagger\rho_S W ,
\label{eq:GammaS_results}
\end{equation}
where $W$ contains the Au--$\pi$ coupling amplitudes and
$\rho_S$ is the reduced Au spectral-density matrix.
The terrace is represented by a triangular lattice, with an
additional site for the adatom when present. 
The prefactor
$C_S$ is calibrated once to a weakly physisorbed benzene
reference and held fixed for all contact geometries.\cite{Olsen2010Vibrationally}

To model lateral electronic coherence in the Au substrate,
we interpolate between nonlocal and site-local spectral-density
matrices,
\begin{equation}
\rho_S^{(\eta)}
=
(1-\eta)\rho_{\rm nl}
+
\eta\rho_{\rm loc},
\label{eq:rho_eta_results}
\end{equation}
where $\rho_{\rm nl}$ is motivated by the laterally coherent
Au(111) Shockley surface state,\cite{kevan1987high,
reinert2001direct,hasegawa1993direct,fiete2003colloquium}
which can contribute more than 30\% of near-Fermi
transmission.\cite{li2021surface}
The site-local reference $\rho_{\rm loc}$ retains only
on-site spectral weight.
Since the relative importance of local and nonlocal
contributions in the reduced molecular contact basis is
not known, we use $\eta=1/2$ as a representative
intermediate case.
The construction includes adatom--terrace correlations.
Details of the substrate kernels and calibration, together
with calculations illustrating the role of $\eta$, are
provided in the ESI\textsuperscript{\dag}.

The scanning electrode is treated similarly. Writing
$D_{\beta i}(\vec r)=D_\beta\chi_i(\vec r)$ for the
matrix element between molecular basis orbital $i$ and apex orbital
character $\beta$,\cite{chen1990tunneling}
\begin{equation}
\Gamma_P(\vec r,E)
=
2\pi
D^\dagger(\vec r,E)
\rho_{\rm apex}(E)
D(\vec r,E).
\label{eq:GammaP_general}
\end{equation}
For the sharp Au apex used here, we retain a single
axially symmetric mode,
$\rho_{\rm apex}\simeq\rho_0|h\rangle\langle h|$.
This choice is motivated by the strong single-channel character
of atomic-scale Au contacts.\cite{scheer1998signature,
cuevas1998microscopic,brandbyge1999conduction}
The retained $s$ and $p_z$ orbital characters contribute
coherently to this mode through the derivative-rule matrix
elements, rather than forming independent transport
channels.\cite{mandi2015chen}
Additional probe details are given in the ESI\textsuperscript{\dag}.

Finally, we include direct probe--substrate tunneling,
modeled using a WKB approximation for tunneling through vacuum
to the extended Au terrace, without separately resolving
a direct path to the adatom.\cite{Repp05,bergfield2024identifying}
We neglect interference between the direct and
molecule-mediated pathways and treat them as parallel channels,
\begin{equation}
\myT_{\rm tot}
\simeq
\myT_\pi+\myT_{\rm dir},
\qquad
S_{\rm tot}
=
\frac{
G_\pi S_\pi+G_{\rm dir}S_{\rm dir}
}{
G_\pi+G_{\rm dir}
}.
\label{eq:direct_parallel}
\end{equation}
The direct contribution establishes a conductance floor and
pulls the total thermopower toward $S_{\rm dir}$ as molecular
transport weakens. Details of the WKB model and its
approximations are given in the ESI\dag.
Unless otherwise stated, calculations are performed in
linear response at $T_0=300$~K with the scanning probe
$4$~\AA{} above the molecular plane.

\begin{figure*}[htb]
    \centering
    \begin{minipage}[b]{.27\textwidth}
        \centering
        \begin{overpic}[width=\linewidth]{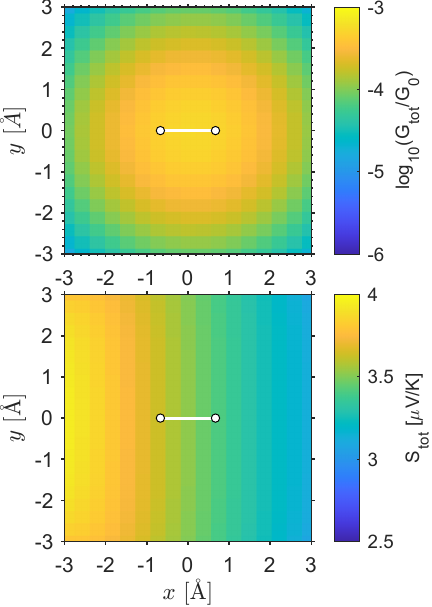}
            \put(12,94){\small $G_{\rm tot}(x,y)$}
            \put(12,44){\small $S_{\rm tot}(x,y)$}
        \end{overpic}
        \par\vspace{3pt}
        \panelcaption{\shortstack{(a) Contact A: Carbon-centered\\adatom}}
        \label{fig:ethylene_spectra_a}
    \end{minipage}\hfill
    \begin{minipage}[b]{.27\textwidth}
        \centering
        \begin{overpic}[width=\linewidth]{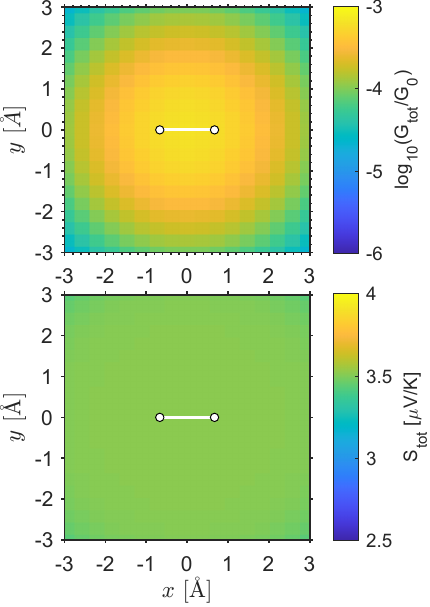}
            \put(12,94){\small $G_{\rm tot}(x,y)$}
            \put(12,44){\small $S_{\rm tot}(x,y)$}
        \end{overpic}
        \par\vspace{3pt}
        \panelcaption{\shortstack{(b) Contact B: Bond-centered\\adatom}}
    \end{minipage}\hfill
    \begin{minipage}[b]{.27\textwidth}
        \centering
        \begin{overpic}[width=\linewidth]{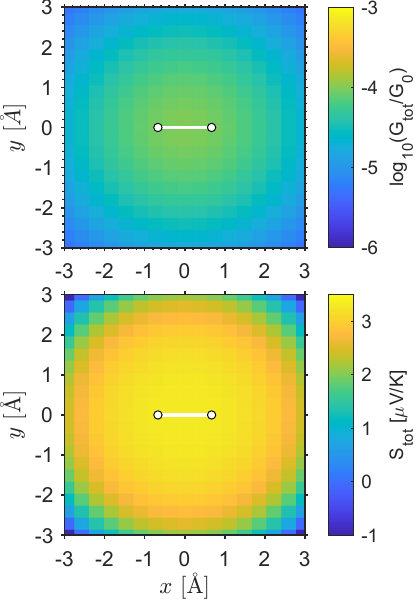}
            \put(12,94){\small $G_{\rm tot}(x,y)$}
            \put(12,44){\small $S_{\rm tot}(x,y)$}
        \end{overpic}
        \par\vspace{3pt}
        \panelcaption{\shortstack{(c) Contact C: Au(111)\\terrace}}
    \end{minipage}

    \par\vspace{0.7em}

    \begin{minipage}[b]{\textwidth}
        \centering
        \includegraphics[width=.65\linewidth]{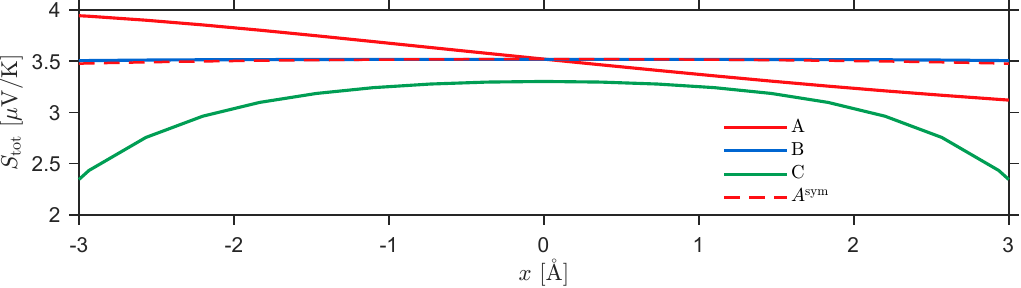}
        \par\vspace{3pt}
        \panelcaption{(d) Thermopower along the molecular axis}
    \end{minipage}  
\caption{%
Calculated total conductance and thermopower images of ethylene
for three substrate contact configurations:
(\textbf{a}) carbon-centered Au adatom (A),
(\textbf{b}) bond-centered Au adatom (B), and
(\textbf{c}) a flat Au(111) terrace (C).
The upper maps show $\log_{10}(G_{\rm tot}/G_0)$ and the lower
maps show $S_{\rm tot}$. The conductance maps share one color scale. The thermopower
maps of A and B share another, while C is shown on its own, wider scale.
The conductance images have similar spatial patterns despite
differences in their absolute magnitudes.
The thermopower images are readily distinguishable:
A exhibits a pronounced left--right asymmetry,
B remains nearly uniform, and C develops symmetric curvature as the direct probe--substrate
contribution gains weight away from the molecule.
(\textbf{d}) Thermopower along the molecular axis.
The dashed curve shows the symmetry-restored $A^{\rm sym}$
construction, obtained by removing the cross-parity substrate
coupling.
Calculations use $\eta=1/2$, $T_0=300$~K,
$\mu_0=-5.31$~eV, and a probe--molecule separation
of $4$~\AA{}.
}
    \label{fig:ethylene_maps}
\end{figure*}

 \begin{figure*}[!htb]
\begin{minipage}[b]{.27\textwidth}
    \centering
            \begin{overpic}[width=\linewidth]{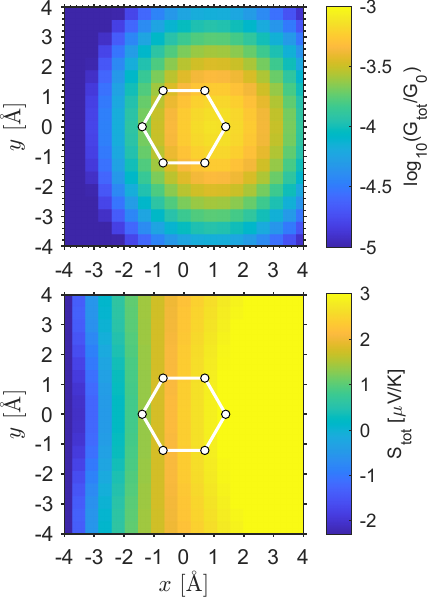}
            \put(12,94){\color{white}\small $G_{\rm tot}(x,y)$}
            \put(12,44){\color{black}\small $S_{\rm tot}(x,y)$}
        \end{overpic}
    \par\vspace{3pt}
    \panelcaption{\shortstack{(a) Contact A: Carbon-centered\\adatom}}
\end{minipage}\hfill
\begin{minipage}[b]{.27\textwidth}
    \centering
        \begin{overpic}[width=\linewidth]{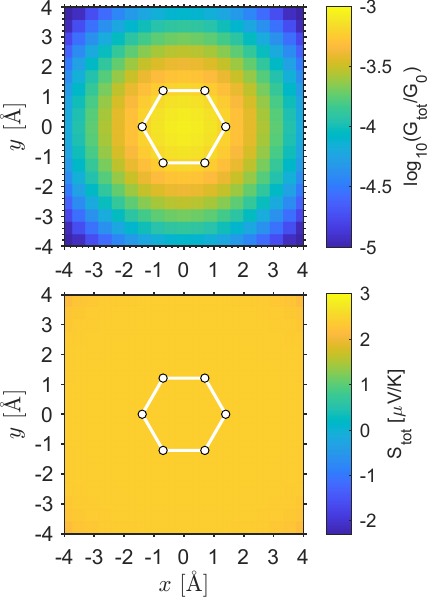}
            \put(12,94){\color{white}\small $G_{\rm tot}(x,y)$}
            \put(12,44){\small $S_{\rm tot}(x,y)$}
        \end{overpic}
    \par\vspace{3pt}
    \panelcaption{\shortstack{(b) Contact B: Ring-centered\\adatom}}
\end{minipage}\hfill
\begin{minipage}[b]{.27\textwidth}
    \centering
        \begin{overpic}[width=\linewidth]{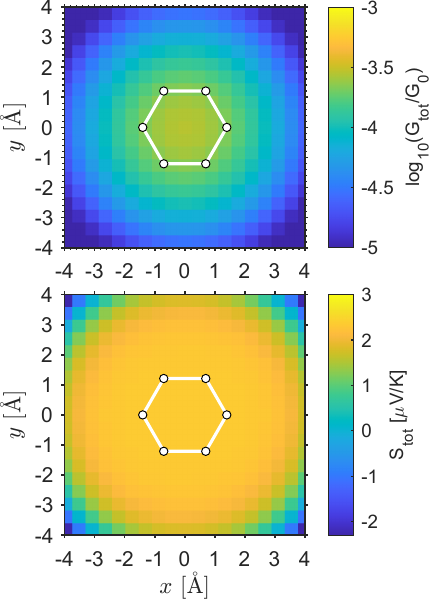}
            \put(12,94){\color{white}\small $G_{\rm tot}(x,y)$}
            \put(12,44){\small $S_{\rm tot}(x,y)$}
        \end{overpic}
    \par\vspace{3pt}
    \panelcaption{\shortstack{(c) Contact C: Au(111)\\terrace}}
\end{minipage}
\caption{%
Calculated total conductance and thermopower images of benzene
for three substrate contact configurations:
(\textbf{a}) carbon-centered Au adatom (A),
(\textbf{b}) ring-centered Au adatom (B), and
(\textbf{c}) a flat Au(111) terrace (C).
The upper maps show $\log_{10}(G_{\rm tot}/G_0)$ and the lower
maps show $S_{\rm tot}$, with each row plotted on a common
color scale.
The conductance images exhibit comparatively simple,
single-lobed spatial patterns, with B and C nearly identical
in form.
The thermopower images show greater spatial variation:
A develops a pronounced spatial structure, B remains nearly
uniform, and C exhibits symmetric curvature as the direct
probe--substrate contribution gains weight away from the molecule.
Values outside the displayed conductance and thermopower ranges are assigned
the corresponding endpoint colors.
Calculations use $\eta=1/2$, $T_0=300$~K,
$\mu_0=-5.31$~eV, and a probe--molecule separation
of $4$~\AA{}.
}
\label{fig:benzene_maps}
\end{figure*}

\subsection{Ethylene: Contact-Controlled Dyson-Channel Interference}

As a first example, we consider an ethylene junction, which provides
a %
direct realization of the symmetry-resolved interference
mechanism developed above.  Because the dominant removal and addition
Dyson contributions have opposite parity under exchange of the two
carbon atoms, a symmetry-preserving contact keeps the two sectors
distinct, whereas a carbon-centered adatom breaks this symmetry and
allows cross-parity mixing within a common coherent substrate amplitude.
The substrate therefore controls not only the relative weight of the
molecular pathways, but whether they are symmetry-allowed to interfere
at all.

We consider three substrate contacts, shown schematically in
Fig.~\ref{fig:ethylene_spectra}a. 
Contacts A and B have identical vertical
geometry and differ only in the lateral position of the same Au adatom,
placed beneath one carbon or the C--C midpoint, respectively.  Contact C
contains no adatom and places ethylene directly above a flat Au(111)
terrace.  Thus A and B compare symmetry-breaking and symmetry-preserving
realizations of the same localized contact, while C provides an extended,
symmetry-preserving reference.  The adatom geometries are controlled
low-coordination contacts rather than equilibrium adsorption structures;
together with the terrace reference, they allow the roles of contact
symmetry and spatial extent to be distinguished.

Figure~\ref{fig:ethylene_spectra}b shows the corresponding MDE
conductance, in units of $G_0=2e^2/h$, and thermopower spectra, with the
probe above carbon C1, directly above the adatom in contact A.  The
horizontal axis is the alignment between the molecular spectrum and the
lead chemical potential, expressed as $\mu$ relative to vacuum.  
At each alignment, the many-body populations and molecular
Onsager functions are recalculated. The direct tunneling
contribution remains fixed at the physical Au(111) operating
point, $\mu_{\rm Au}=-5.31$~eV,\cite{crc2016handbook}
marked by the vertical line.

With the probe fixed above carbon C1, we obtain
$(S_{\rm tot}^{A},S_{\rm tot}^{B},S_{\rm tot}^{C})
=(3.626,\,3.520,\,3.283)~\mu{\rm V/K}$, with corresponding
conductances
$(G_{\rm tot}^{A},G_{\rm tot}^{B},G_{\rm tot}^{C})
=(4.78,\,5.87,\,0.920)\times10^{-4}G_0$.
The thermopowers lie within
$0.34~\mu{\rm V/K}$, and the two adatom contacts A and B are
particularly difficult to distinguish: they differ by only
$0.11~\mu{\rm V/K}$ in thermopower and about $20\%$ in conductance.
Both observables are well known to vary substantially from junction
to junction in single-molecule experiments,
\cite{xiao2004measurement,venkataraman2006single,evers2020advances,
reddy2007thermoelectricity,baheti2008probing}
with spreads comparable to or larger than the A--B differences found
here. Fixed-position measurements of either observable therefore provide only
a weak signature of the microscopic contact geometry.

Surprisingly, the fixed-position spectra remain remarkably similar
over much of the energy range, with pronounced differences
emerging mainly near the molecular resonances.
Although molecular level alignment can be modified through electrode
selection and chemical modification,\cite{evangeli2013engineering,
aradhya2013single,xiang2016molecular}
or tuned in situ through electrostatic and electrochemical
gating,\cite{huang2015break,song2011single,perrin2015single}
the several-eV shifts needed to access these distinguishing
features are likely beyond the practical tuning range
for a fixed junction.

In contrast, a spatial scan reveals striking differences between
these junctions.
Figure~\ref{fig:ethylene_maps}a--c shows the calculated
conductance and thermopower images at the physical Au alignment.
Despite substantial differences in their absolute magnitudes,
the conductance images retain nearly identical spatial patterns,
whereas the thermopower images are immediately distinguishable.
Contact A develops an approximately linear gradient along the
molecular axis, B is nearly uniform, and C exhibits symmetric
curvature as direct probe--substrate tunneling gains relative
weight away from the molecule.
The molecular-axis cuts in Fig.~\ref{fig:ethylene_maps}d
make these differences particularly clear.

These observations can be quantified using the Pearson correlation
coefficient for each pair of images, calculated over the displayed
region.
For the raw total conductance, the coefficients are
$\myC_G^{AB}=\myC_G^{AC}=0.9956$ and
$\myC_G^{BC}=1.0000$, whereas for thermopower they are
$\myC_S^{AB}=0.0541$, $\myC_S^{AC}=0.0522$, and
$\myC_S^{BC}=0.9907$.
The maximum conductances are
$(G_{\max}^{A},G_{\max}^{B},G_{\max}^{C})
=(5.39,\,6.39,\,1.00)\times10^{-4}G_0$.
Contacts B and C have nearly identical conductance
morphologies despite a more than sixfold difference in
their peak conductances.
Contact A likewise produces a conductance pattern
nearly identical to those of B and C, but a thermopower image
essentially uncorrelated with either.

An A--B comparison is particularly informative here because the two
junctions have identical vertical geometries but differ in the
lateral position of the Au adatom, breaking carbon-exchange
symmetry in contact A.
Within the displayed region, the thermopower of contact A varies
from $3.08$ to $3.94~\mu{\rm V/K}$, whereas B remains nearly
uniform between $3.43$ and $3.52~\mu{\rm V/K}$.
The root-mean-square (RMS) difference between the two thermopower
maps is $0.251~\mu{\rm V/K}$, with a maximum local difference of
$0.433~\mu{\rm V/K}$.
Single-molecule thermopower measurements have achieved
statistical uncertainties approaching $0.1~\mu{\rm V/K}$.
\cite{Xu2023}
These results suggest that the predicted thermopower contrast
may be experimentally accessible, although comparable precision
in spatial scans of individual molecules has yet to be demonstrated.

These results suggest that carbon-exchange symmetry determines
whether opposite-parity Dyson contributions can interfere.
We test this interpretation by restoring that symmetry in
the substrate coupling.
Defining
$|\pm\rangle=(|1\rangle\pm|2\rangle)/\sqrt{2}$ and
$P_\pm=|\pm\rangle\langle\pm|$, we construct a symmetry-restored
control for contact A,
\begin{equation}
\Gamma_S^{\rm sym}
=
P_+\Gamma_S P_+
+
P_-\Gamma_S P_- ,
\label{eq:Gamma_sym}
\end{equation}
which leaves the parity-diagonal substrate couplings unchanged
while removing only the cross-parity block.
The result is shown as the dashed curve in
Fig.~\ref{fig:ethylene_maps}d. To quantify the asymmetry,
we define the component of the molecular-axis line cut that
is odd under carbon exchange,
$S_{\rm odd}(x)=[S(x,0)-S(-x,0)]/2$.
For contact A, $|S_{\rm odd}|$ reaches
$0.406~\mu{\rm V/K}$ at the edge of the displayed range,
whereas for the symmetry-restored control it remains below
$10^{-14}~\mu{\rm V/K}$. The odd thermopower response can
therefore be attributed to cross-parity mixing in the
substrate coupling, which allows opposite-parity Dyson
contributions to interfere within a common transport amplitude.

This contrast does not require a change in the number of
dominant contact modes, which remains close to one for all
three contacts as shown by the contact diagnostics in the
ESI\textsuperscript{\dag}. Instead, changing the contact
symmetry changes the coherent molecular superposition
addressed by the substrate. The resulting interference
produces a distinct spatial thermopower response, making
contact symmetry visible in an image whose corresponding
conductance morphology remains nearly unchanged.

\subsection{Benzene}
\label{sec:benzene}

Ethylene makes the connection between contact-selected quantum interference
and the resulting transport image clear because of its relatively sparse
molecular spectrum.  We next consider benzene, which provides a more
demanding test of whether the additional information carried by thermopower
survives in a larger interacting $\pi$ space, where many more addition and
removal transitions contribute.  We consider three substrate contacts: a
carbon-centered adatom (A), a ring-centered adatom (B), and the pristine
Au(111) terrace (C).  The resulting conductance and thermopower images are
shown in panels a--c of Fig.~\ref{fig:benzene_maps}.

The conductance images remain comparatively simple, with a
dominant single-lobed spatial response. Contact A displaces
and reshapes this profile relative to the molecular frame,
whereas the ring-centered adatom B and terrace C produce
nearly identical conductance morphologies.
Over the displayed region, the Pearson correlation
coefficients for the raw total conductance are
$\myC_G^{AB}=0.7967$,
$\myC_G^{AC}=0.7973$, and
$\myC_G^{BC}=0.999918$.
The corresponding thermopower correlations are
$\myC_S^{AB}=0.1969$,
$\myC_S^{AC}=0.2107$, and
$\myC_S^{BC}=0.9877$.
These correlations show that contact A is far more distinct
from B and C in thermopower morphology than in conductance
morphology, whereas B and C remain strongly correlated in
both observables.

The thermopower differences are also substantial. 
The RMS differences between the A--B and A--C maps are
$1.93$ and $1.82~\mu{\rm V/K}$, respectively, with maximum
local differences of $5.23$ and $5.48~\mu{\rm V/K}$.
The A--B contrast is predominantly molecular: removing the
direct probe--substrate channel changes the RMS difference
only from $1.93$ to $1.81~\mu{\rm V/K}$.
Thus, the richer interacting spectrum of benzene does not
wash out the contact dependence of the molecular thermopower
response.

The B--C comparisons in both ethylene and benzene point to the
broader potential of scanning thermopower microscopy to reveal
physical and chemical information that conventional STM
conductance maps can miss.
Here, we see its sensitivity to weak transport pathways
that leave little discernible signature in conductance images.
For benzene, the B and C thermopower maps remain strongly correlated in shape but are visually distinguishable because their spatial variations differ substantially in magnitude;
removing the direct probe--substrate channel reduces their
RMS difference from $0.971$ to just $0.127~\mu{\rm V/K}$.
Although the direct terrace channel contributes only
$1.81\times10^{-6}G_0$ in absolute conductance, its relative
weight grows away from the molecule, substantially modifying
the thermopower response.
This interpretation is supported by the cutoff-sensitivity
test in the ESI\textsuperscript{\dag}, where reducing the direct
background drives the B--C contrast toward its molecular-only
value while leaving the A--B contrast largely unchanged.

These examples show that scanning thermopower can make
differences in the energy dependence of transmission visible
as spatial contrast, without requiring access to distant
molecular resonances.
Such contrast can arise from coherent interference between
molecular pathways or from changes in the relative weight
of parallel transport channels.

\section*{Conclusions}

Whereas conventional tunneling microscopy images the electrical
response of a junction, scanning thermopower images its
thermoelectric response, exposing spectral changes that can
leave conductance patterns nearly unchanged.
Our many-body formulation retains the exact Dyson-transition
structure of the interacting molecule within the electrode-dressed
junction Green's function, while the contact-mode decomposition
reveals how contact geometry determines which contributions
can interfere.

Ethylene and benzene junction calculations demonstrate how this
additional information appears in spatial transport images.
In ethylene, for example, moving a single Au adatom changes the contact
symmetry while leaving the conductance patterns nearly identical
($\myC_G^{AB}=0.9956$), whereas the thermopower images are
essentially uncorrelated ($\myC_S^{AB}=0.0541$).
Restoring contact symmetry eliminates the exchange-odd
thermopower component, identifying cross-parity interference
as its origin.
In benzene, contact-dependent molecular interference remains
visible in a much richer interacting spectrum, while even a
weak direct tunneling contribution can substantially alter the
thermopower image. 
Together, these results show that scanning
thermopower is sensitive both to coherent interference between
molecular pathways and to changes in the relative participation
of parallel transport channels.

Scanning thermopower can thus act as a quantum-transport
interferogram, converting interference-induced changes in the
energy dependence of transmission into spatial contrast that
conventional tunneling images can miss.
Although a spatially resolved thermopower map of a single
molecule has yet to be measured, scanning thermoelectric
microscopy and single-molecule thermopower measurements have
each been demonstrated. Bringing these capabilities together
could open a new way to image the interplay of molecular
chemistry, contact symmetry, and quantum coherence at the
nanoscale.

\section*{Author contributions}
J.P.B.: conceptualization, methodology, software, formal analysis,
investigation, visualization, writing, review, editing.  H.J.: code validation, writing, review and
editing.

\section*{Conflicts of interest}
There are no conflicts to declare.

\section*{Data availability}
The numerical data underlying Figs.~1--3 are available from the authors
upon reasonable request.

\section*{Acknowledgements}
This material is based upon work supported by the National Science
Foundation Quantum Information Science (QIS) program under Award
No.~PHY-2412920.

\balance

\providecommand*{\mcitethebibliography}{\thebibliography}
\csname @ifundefined\endcsname{endmcitethebibliography}
{\let\endmcitethebibliography\endthebibliography}{}

\end{document}


\maketitle

\section{Molecular Hamiltonian and Screening}
\label{sec:SI_molecular}

The molecular Hamiltonians used in the transport calculations are
constructed within the $\pi$-electron effective-field-theory
($\pi$-EFT) framework of Ref.~\citenum{barr2012effective}.  The
starting point is the full electronic Hamiltonian in an atomic-orbital
basis.  A reduced basis is formed by retaining explicitly only the
degrees of freedom essential to the $\pi$-electron dynamics, while the
aggregate effects of the omitted electronic degrees of freedom are
incorporated through renormalized one- and two-body parameters.

For the systems considered here, the resulting Hamiltonian is written
in the localized $\pi$-orbital basis as
\begin{align}
\hat H_{\rm mol}
={}&
\sum_{n,\sigma}
\varepsilon_{n\sigma}\hat\rho_{n\sigma}
-
\sum_{\langle n,m\rangle,\sigma}
\left(
t_{nm}\hat d^\dagger_{n\sigma}\hat d_{m\sigma}
+
{\rm H.c.}
\right)
+
\frac{1}{2}
\sum_{nm}
U_{nm}\hat q_n\hat q_m ,
\label{eq:SI_Hmol}
\end{align}
where
\begin{equation}
\hat\rho_{n\sigma}
=
\hat d^\dagger_{n\sigma}\hat d_{n\sigma},
\qquad
\hat q_n
=
\sum_\sigma\hat\rho_{n\sigma}-1,
\end{equation}
$t_{nm}$ is the effective $\pi$-electron hopping matrix element
and $U_{nm}$ is the renormalized electron--electron interaction.

Within $\pi$-EFT, locality of the effective Hamiltonian reduces the
general four-index Coulomb interaction to density--density form,
$U_{nmkl}\rightarrow\delta_{nl}\delta_{mk}U_{nm}$.
\cite{barr2012effective}
For distinct sites, $U_{nm}$ is represented by a multipole expansion of
the renormalized $\pi$ orbitals,
\begin{align}
U_{nm}
={}&
U_{nn}\delta_{nm}
+
(1-\delta_{nm})
\left(
U_{nm}^{MM}
+
U_{nm}^{QM}
+
U_{mn}^{QM}
+
U_{nm}^{QQ}
\right)
+
{\cal O}(r_{nm}^{-6}),
\label{eq:SI_Unm}
\end{align}
where the retained terms are the monopole--monopole,
quadrupole--monopole, and quadrupole--quadrupole interactions.
The corresponding contributions scale as $r^{-1}$, $r^{-3}$, and
$r^{-5}$, respectively.\cite{barr2012effective}
An effective dielectric constant $\epsilon$ accounts for the
polarizability of the molecular $\sigma$ and core electrons that are
not retained explicitly in the active $\pi$ space.

The parameters were determined by a simultaneous fit to the vertical
ionization energy, vertical electron affinity, and the three lowest
singlet and three lowest triplet excitation energies of gas-phase
benzene.\cite{barr2012effective}
The resulting parameter set is
\begin{equation}
t=2.70~{\rm eV},
\qquad
U_{nn}=9.69~{\rm eV},
\qquad
\epsilon=1.56,
\qquad
Q=-0.65\,e\,\text{\AA}^2 ,
\label{eq:SI_piEFT_parameters}
\end{equation}
where $Q$ is the $zz$ component of the quadrupole moment of the
effective $\pi$ orbital.  We use this same parameter set for both the
ethylene and benzene calculations reported here.  Ethylene is
represented by two carbon $p_z$ orbitals in a planar geometry with a
C--C bond length of $1.339~\text{\AA}$.

Screening by the metallic environment is incorporated separately using
the image-multipole construction of Ref.~\citenum{barr2012effective}.
For an orbital $m$, let $U_{nm}^{(i)}$ denote the interaction between
orbital $n$ and the image multipoles induced by orbital $m$.  The
screened interaction matrix is then
\begin{equation}
\widetilde U_{nm}
=
U_{nm}
+
\delta_{nm}U_{nn}^{(i)}
+
\frac{1}{2}
(1-\delta_{nm})
\left(
U_{nm}^{(i)}
+
U_{mn}^{(i)}
\right),
\label{eq:SI_Uscreen}
\end{equation}
which preserves the symmetry of the Coulomb matrix.
For the calculations reported in the main text, screening is generated
by the Au(111) substrate image plane; probe-induced image screening is
not included.

For the contact comparisons reported here, the screened molecular
Hamiltonian is constructed once for a common reference electrostatic
environment and then held fixed.  The reference is the terrace
geometry, with the molecular plane $3.6~\text{\AA}$ above the outermost
Au(111) nuclear plane.  The planar image surface is placed one Au
covalent radius, $1.36~\text{\AA}$, outside that plane on the vacuum
side,\cite{cordero2008covalent,PhysRevB.30.5669} giving a
molecule--image-plane separation of $2.24~\text{\AA}$.  The different
substrate geometries therefore enter through the tunneling-width matrix
$\Gamma_S$ and, where applicable, through the probe--terrace separation
entering the direct tunneling background.  This construction isolates
the effect of contact geometry from changes in the screened molecular
many-body spectrum.

The screened interaction matrix $\widetilde U_{nm}$ is used in
Eq.~\eqref{eq:SI_Hmol} before the molecular many-body problem is
diagonalized.  Thus the molecular Green's function
$\myG_{\rm mol}$ already contains the long-range electrostatic
renormalization produced by the substrate, while tunneling to the
electrode continua is introduced subsequently through the tunneling
self-energy in the molecular Dyson equation.  The molecular
Hamiltonian is diagonalized exactly in the complete Fock space of the
active $\pi$ orbitals, and the resulting many-body eigenstates and
transition matrix elements are retained in the full Lehmann
representation of $\myG_{\rm mol}$.

\section{Au(111) Substrate}
\label{sec:substrate_esi}

\subsection{Coupling Model and Calibration}

The substrate coupling is constructed directly from the real-space Au
geometry, prior to projection onto molecular symmetry or Dyson
subspaces.  For retained Au sites $R$ and molecular $\pi$ orbitals $i$,
the substrate tunneling-width matrix is written
\begin{equation}
\Gamma_S
=
C_S W^\dagger\rho_S W ,
\label{eq:GammaS_CS}
\end{equation}
where $W$ contains the geometry-dependent Au--molecule coupling
amplitudes and $\rho_S$ is the reduced surface spectral-density matrix.
The overall coupling scale is contained in $C_S$.

For a molecular $\pi$ orbital centered at $\vec R_i$ with local axis
$\hat n_i$, we take
\begin{equation}
W_{Ri}
=
\hat n_i\!\cdot\!(\vec R-\vec R_i)
\exp\!\left[-\zeta_\pi|\vec R-\vec R_i|\right],
\label{eq:substrate_W}
\end{equation}
with $\zeta_\pi=1.55$~\AA$^{-1}$.  This form retains both the
orientation of the molecular $p$ orbital and the full
three-dimensional Au--molecule separation; its overall normalization
is absorbed into $C_S$.  The outermost Au(111) layer is represented by
a triangular lattice with nearest-neighbor spacing
$a_{\rm Au}=2.885$~\AA.  Au sites within
$R_{\rm lat}=6.0~\text{\AA}$ of at least one retained molecular
$\pi$ orbital are included in the reduced substrate representation.

The coupling scale is calibrated once using a benzene $\pi$ ring
$3.6$~\AA{} above Au(111) in the bridge registry, with the site-local
reference $\rho_S={\bf 1}$.  If $P_H$ denotes the projector onto the
two-dimensional benzene HOMO subspace, $C_S$ is chosen such that
\begin{equation}
\bar\Gamma_H
=
\frac{1}{2}\Tr{P_H\Gamma_S}
=
10~{\rm meV}.
\label{eq:substrate_calibration}
\end{equation}
The $10$~meV reference width is motivated by the calculated
HOMO resonance broadening of benzene on Au(111)
reported by Olsen and Schi{\o}tz.\cite{Olsen2010Vibrationally}
The resulting $C_S$ is then held fixed as the molecular geometry,
registry, adsorption height, adatom configuration, and
spectral-density model are varied.  No subsequent normalization of
$\Gamma_S$ is performed.

At the physisorption heights considered here, the residual dependence
on the lateral registry of a molecule above the pristine Au(111)
terrace is weak.  Explicit atop, bridge, and hollow calculations give
nearly identical normalized conductance morphologies, so the bridge
registry used for the calibration does not introduce a significant
registry-specific spatial structure.

\pagebreak
\subsection{Electrode Coherence}
\label{sec:electrode_coherence}

To represent lateral coherence within the retained Au surface
subspace, we use
\begin{equation}
[\rho_S^{(\eta)}]_{RR'}
=
(1-\eta)
J_0\!\left(
k_{\rm SS}|\vec R_\parallel-\vec R'_\parallel|
\right)
+
\eta\delta_{RR'},
\qquad
0\leq\eta\leq1 ,
\label{eq:rhoS_eta}
\end{equation}
where $\vec R_\parallel$ is the lateral projection of the Au-site
position, $J_0$ is the zeroth-order Bessel function, and
$k_{\rm SS}=0.17$~\AA$^{-1}$ is the Fermi wave vector of the Au(111)
Shockley surface state.\cite{reinert2001direct}
The $J_0$ kernel is the angular average of plane-wave phase factors on
an isotropic two-dimensional constant-$k$ contour and provides a
nonlocal surface-state reference, while the second term is site local.

\begin{figure}[tb]
    \centering
    \includegraphics[width=\linewidth]
    {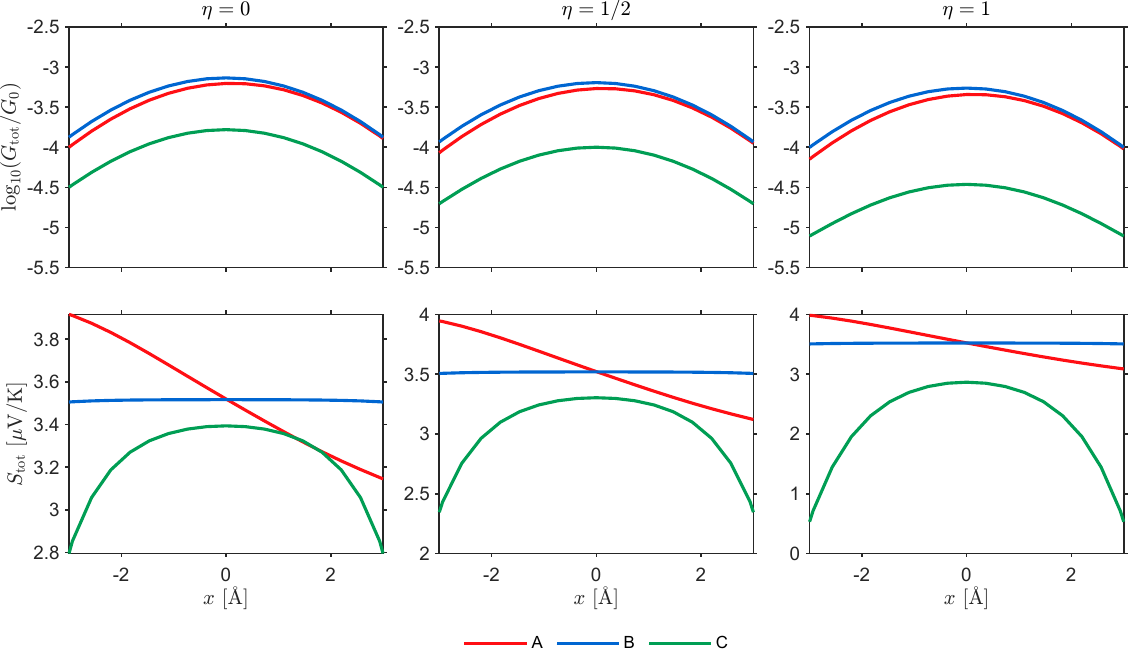}
\caption{%
Sensitivity of the ethylene transport profiles to the substrate
spectral-density model.  Molecular-axis line cuts through the two
carbon atoms are shown for the conductance (upper row) and thermopower
(lower row) of contacts A--C at (\textbf{a}) $\eta=0$,
(\textbf{b}) $\eta=1/2$, and (\textbf{c}) $\eta=1$.
Changing $\eta$ modifies the absolute hybridization and thermopower
profiles but preserves their qualitative contact dependence.  The
conductance profiles remain strongly correlated, while the
carbon-centered contact A retains a symmetry-breaking thermopower
component and the symmetry-preserving midpoint contact B remains
nearly uniform.}
\label{fig:eta_controls}
\end{figure}

Equation~\eqref{eq:rhoS_eta} is a reduced representation of the Au
surface spectral density rather than a microscopic Au(111) surface
Green's function.  In particular, $\eta$ interpolates between two
limiting spatial-correlation structures and is not a dephasing
probability: no fictitious probe or phase-randomizing self-energy is
introduced.\cite{erdogan2025dephasing}
Both limits have identical diagonal spectral weight, while their
off-diagonal correlations modify both the magnitude and the modal
composition of $\Gamma_S$.  Since their relative weight is not fixed
microscopically within the present reduced model, the main calculations
use $\eta=1/2$, with $\eta=0$ and $1$ serving as limiting controls.
The value $\eta=1/2$ is not a fitted Au material parameter.

Figure~\ref{fig:eta_controls} shows the corresponding ethylene
transport profiles across the full interpolation.  Changing $\eta$
modifies the absolute hybridization and, most strongly for the terrace
contact, the participation of secondary substrate modes.  It does not,
however, change the symmetry classification of the contacts: A retains
finite cross-parity coupling, whereas B and C remain parity diagonal.
Correspondingly, the conductance profiles remain strongly correlated,
while the symmetry-breaking thermopower response of A persists
throughout the interpolation.

\subsection{Ethylene Contact Diagnostics}
\label{sec:ethylene_contacts_esi}

An Au adatom is included as an additional electrode site before
$\rho_S$ and $\Gamma_S$ are constructed.  For $\eta<1$, the
corresponding adatom--terrace cross terms are therefore retained.
The Au--molecule amplitudes in Eq.~\eqref{eq:substrate_W} depend on
the full three-dimensional Au--molecule separation, whereas the
nonlocal kernel in Eq.~\eqref{eq:rhoS_eta} depends only on lateral
Au--Au separation.  Applying the same lateral kernel to
adatom--terrace correlations is an explicit approximation of the
reduced electrode model.

For ethylene, contacts A and B contain the same Au adatom positioned
$2.4$~\AA{} above the outermost terrace plane, with the molecular
plane $2.3$~\AA{} above the adatom center.  Contact A places the
adatom beneath one carbon atom, whereas contact B places it beneath
the C--C midpoint.  Contact C contains no adatom and places the
molecular plane $3.6$~\AA{} above the Au(111) terrace.  All three
geometries use the same calibrated $C_S$; in particular,
$\Tr{\Gamma_S}$ is not matched between contacts.  The molecular
Hamiltonian, including electrode image screening, is constructed
once in the common reference electrostatic environment described
above and is then held fixed across A--C, so that the comparison
isolates changes in the substrate coupling geometry.

The eigenvectors of $\Gamma_S$ define the coherent molecular
superpositions addressed by the substrate, while its eigenvalues
$\lambda_m$ give their coupling strengths.  We characterize the
number of appreciably participating modes using
\begin{equation}
r_{\rm eff}
=
\frac{\left(\Tr{\Gamma_S}\right)^2}
     {\Tr{\Gamma_S^2}}
=
\frac{\left(\sum_m\lambda_m\right)^2}
     {\sum_m\lambda_m^2}.
\label{eq:r_eff}
\end{equation}
Thus $r_{\rm eff}\rightarrow1$ when a single contact mode dominates,
while $r_{\rm eff}$ approaches the matrix rank when the nonzero modes
contribute equally.

For ethylene, the contact symmetry can be exposed directly in the
carbon-exchange basis
\begin{equation}
|\pm\rangle
=
\frac{|1\rangle\pm|2\rangle}{\sqrt{2}},
\end{equation}
for which we define
\begin{equation}
\widetilde{\Gamma}_{S,ab}
=
\langle a|\Gamma_S|b\rangle ,
\qquad
a,b\in\{+,-\}.
\label{eq:Gamma_parity}
\end{equation}
The normalized cross-parity coupling
\begin{equation}
\xi
=
\frac{
2\left|\widetilde{\Gamma}_{S,\pm}\right|
}{
\Tr{\Gamma_S}
}
\label{eq:xi}
\end{equation}
provides a convenient measure of symmetry breaking by the substrate.
A carbon-exchange-symmetric contact has $\xi=0$, whereas
$\xi>0$ indicates coherent coupling between the even and odd molecular
sectors.

The production contact diagnostics at $\eta=1/2$ are given in
Table~\ref{tab:contacts}.  Contacts A and B are both strongly dominated
by a single substrate mode despite their different symmetry: the
carbon-centered adatom produces substantial cross-parity coupling,
whereas the midpoint adatom is parity diagonal.  The terrace contact
also preserves carbon-exchange symmetry but has a somewhat larger
secondary-mode contribution.

\begin{table}[tb]
\centering

\begin{tabular}{lrrrrrrr}
\hline\hline
Contact &
$\lambda_1$ &
$\lambda_2$ &
$r_{\rm eff}$ &
$\Tr{\Gamma_S}$ &
$\widetilde{\Gamma}_{S,++}$ &
$\widetilde{\Gamma}_{S,--}$ &
$\xi$ \\
\hline
A
& 409.276 & 0.300 & 1.0015 & 409.577 & 385.347 & 24.229 & 0.4687 \\
B
& 457.354 & 0.098 & 1.0004 & 457.453 & 457.354 & 0.098 & 0 \\
C
& 70.090 & 1.767 & 1.0504 & 71.857 & 70.090 & 1.767 & 0 \\
\hline\hline
\end{tabular}
\caption{%
Contact-mode diagnostics for the three ethylene substrate contacts at
the production value $\eta=1/2$.  Broadening energies are given in
meV.  $\widetilde{\Gamma}_{S,++}$ and
$\widetilde{\Gamma}_{S,--}$ are the parity-diagonal substrate
couplings defined in Eq.~\eqref{eq:Gamma_parity}, and $\xi$ is the
normalized cross-parity coupling of Eq.~\eqref{eq:xi}.}
\label{tab:contacts}
\end{table}

The dependence of these contact properties on the electrode
spectral-density model is summarized in
Table~\ref{tab:eta_contact_modes}.  Contacts A and B remain
essentially single-mode throughout the interpolation, whereas the
terrace develops a larger secondary-mode contribution as $\eta$
approaches the site-local limit.  At the same time, the symmetry
structure is unchanged: $\xi$ remains finite for A and vanishes for B
and C at all three values of $\eta$.  Thus the qualitative change in
the ethylene thermopower image is tied to the symmetry of the
molecular superposition addressed by the contact rather than to a
particular choice of substrate coherence model.

\begin{table}[tb]
\centering

\begin{tabular}{ccrrr}
\hline\hline
$\eta$ & Contact &
$\Tr{\Gamma_S}$ (meV) &
$r_{\rm eff}$ &
$\xi$ \\
\hline
0
& A & 470.747 & 1.0004 & 0.4416 \\
& B & 524.297 & 1.0002 & 0 \\
& C & 117.690 & 1.0133 & 0 \\[2pt]

$1/2$
& A & 409.577 & 1.0015 & 0.4687 \\
& B & 457.453 & 1.0004 & 0 \\
& C & 71.857  & 1.0504 & 0 \\[2pt]

1
& A & 348.406 & 1.0014 & 0.5054 \\
& B & 390.608 & 1.0007 & 0 \\
& C & 26.025  & 1.2335 & 0 \\
\hline\hline
\end{tabular}
\caption{%
Dependence of the ethylene substrate contacts on the reduced Au(111)
spectral-density model.  $\Tr{\Gamma_S}$ gives the total substrate
broadening, $r_{\rm eff}$ is the effective contact participation rank,
and $\xi$ is the normalized cross-parity coupling defined in
Eq.~\eqref{eq:xi}.  Varying $\eta$ changes both the hybridization
strength and, most strongly for the terrace contact, the modal
participation, while the symmetry classification of the contacts is
unchanged.}
\label{tab:eta_contact_modes}
\end{table}

To isolate the role of cross-parity substrate coupling in contact A,
we construct the symmetry-restored contact
\begin{equation}
\Gamma_S^{\rm sym}
=
P_+\Gamma_SP_+
+
P_-\Gamma_SP_- ,
\qquad
P_\pm=|\pm\rangle\langle\pm|.
\label{eq:Gamma_sym_esi}
\end{equation}
This removes only the cross-parity block of $\Gamma_S$ while preserving
its parity-diagonal matrix elements and trace.  The full transport
calculation is then repeated using $\Gamma_S^{\rm sym}$, with the
molecular Hamiltonian, probe coupling, level alignment, temperature,
and direct tunneling background otherwise unchanged.

To quantify the symmetry-breaking thermopower response along the
molecular axis, we define
\begin{equation}
S_{\rm odd}(x)
=
\frac{S(x,0)-S(-x,0)}{2}.
\label{eq:Sodd_esi}
\end{equation}
The symmetry-restoration test is robust throughout the interpolation
of the reduced electrode spectral-density model.  At $\eta=0$, $1/2$,
and $1$, respectively, the maximum odd component along the full
calculated molecular-axis line cut is
$0.439$, $0.469$, and $0.510~\mu{\rm V/K}$.  Restricting the
$\eta=1/2$ line cut to the displayed range of the main-text figure
gives $\max|S_{\rm odd}|=0.406~\mu{\rm V/K}$, the value quoted in the
main text.  After removal of the cross-parity block, the corresponding
full-line values are
$5.1\times10^{-15}$, $6.9\times10^{-15}$, and
$5.1\times10^{-15}~\mu{\rm V/K}$, respectively.  The
symmetry-restored response therefore remains zero to numerical
precision throughout the interpolation, showing that the odd
thermopower component is tied to substrate-induced parity mixing
rather than to a particular choice of $\eta$.  No separately defined
``interference contribution'' is subtracted from the thermopower.

\subsection{Benzene Contact Geometry}
\label{sec:benzene_contacts_esi}

For the benzene calculations shown in the main text, we retain three
substrate geometries: a carbon-centered Au adatom (A), a ring-centered
Au adatom (B), and the pristine Au(111) terrace (C).  For the two
adatom geometries, the adatom center is positioned
$2.4~\text{\AA}$ above the outermost terrace plane and the molecular
plane is $2.3~\text{\AA}$ above the adatom center, placing the benzene
plane $4.7~\text{\AA}$ above the terrace.  For the pristine terrace
geometry, the molecular plane is $3.6~\text{\AA}$ above the outermost
Au layer.  The underlying Au(111) terrace uses the same bridge-registry
lattice in all three cases, with a fixed in-plane lattice rotation of
$10^\circ$.  The same globally calibrated $C_S$ is used throughout,
and no contact-by-contact normalization of $\Gamma_S$ is performed.

\section{Scanning-Probe Coupling}
\label{sec:probe_appendix}

The probe enters the transport calculation through its tunneling-width
matrix.  Its lateral profile determines how the retained molecular
$\pi$-orbital basis is sampled as the probe is scanned, while its rank
determines the number of distinguishable probe apertures that contribute
to transport.  Here we specify the spatial form, orbital composition,
rank, and overall calibration of the production probe model.

In the retained apex-orbital basis, the probe broadening is written
\begin{equation}
\Gamma_P(\vec R_P,E)
=
2\pi\,
D^\dagger(\vec R_P,E)\,
\rho_{\rm apex}(E)\,
D(\vec R_P,E),
\label{eq:GammaP_general_esi}
\end{equation}
where $\rho_{\rm apex}$ is the tip spectral-density matrix projected
onto the apex-atom orbital subspace and $D_{\beta i}$ is the tunneling
matrix element between apex orbital character $\beta$ and molecular
basis orbital $i$.  We evaluate $D$ using Chen's derivative rule rather
than the isotropic Tersoff--Hamann approximation.
\cite{Tersoff85,chen1990tunneling,Chen93}

For molecular basis orbital $i$, centered at $\vec R_i$ with local
$\pi$ axis $\hat n_i$, and probe position $\vec R_P$, define
\begin{equation}
\vec r_i
=
\vec R_P-\vec R_i,
\qquad
r_i
=
|\vec r_i|.
\end{equation}
The asymptotic $\pi$-orbital amplitude at the apex is represented by
\begin{equation}
\psi_i(\vec R_P)
=
(\hat n_i\cdot\vec r_i)\,
e^{-\kappa_P r_i},
\label{eq:probe_psi}
\end{equation}
with
$\kappa_P=\sqrt{2m_e\Phi_{\rm Au}}/\hbar=1.18$~\AA$^{-1}$
for the Au work function
$\Phi_{\rm Au}=5.31$~eV.\cite{michaelson1977work}
This decay constant describes propagation through the probe--sample
vacuum barrier near the Au chemical potential and is distinct from the
localized-orbital exponent $\zeta_\pi$ used in the substrate coupling
model of Sec.~\ref{sec:substrate_esi}.

For an apex axis along $z$, the retained Chen derivative operators are
\cite{chen1990tunneling}
\begin{equation}
D_s=1,
\qquad
D_{p_z}
=
\frac{1}{\kappa_P}\frac{\partial}{\partial z},
\qquad
D_{d_{z^2}}
=
\frac{3}{\kappa_P^2}\frac{\partial^2}{\partial z^2}-1,
\label{eq:Chen_ops}
\end{equation}
so that
\begin{equation}
D_{\beta i}(\vec R_P)
=
D_\beta\psi_i(\vec R_P).
\end{equation}

For a sharp Au apex we take the spectral density in the thermal window
to be dominated by a single apex mode that is totally symmetric about
the apex axis,
\begin{equation}
\rho_{\rm apex}
\simeq
\rho_0|h\rangle\langle h|.
\end{equation}
This choice is motivated by the strong single-channel character of
atomic-scale Au contacts.
\cite{scheer1998signature,cuevas1998microscopic,
brandbyge1999conduction}
Equation~\eqref{eq:GammaP_general_esi} then reduces to the rank-one form
\begin{equation}
\Gamma_P(\vec R_P)
=
\Gamma_0
|v(\vec R_P)\rangle
\langle v(\vec R_P)|,
\qquad
v_i(\vec R_P)
=
\sum_\beta
h_\beta D_{\beta i}(\vec R_P),
\label{eq:GammaP_appendix}
\end{equation}
so the orbital characters contained in the apex state contribute
coherently to a single probe transport aperture.

For the production calculations we choose
\begin{equation}
|h_s|^2=0.70,
\qquad
|h_{p_z}|^2=0.30,
\qquad
|h_{d_{z^2}}|^2=0,
\end{equation}
with the retained $s$ and $p_z$ components taken real and with the
relative sign corresponding to a hybrid lobe directed toward the
sample.  Thus the production apex is a coherent $s$--$p_z$ hybrid.
The $d_{z^2}$ derivative operator is retained in
Eq.~\eqref{eq:Chen_ops} as part of the general construction, but its
weight is set to zero in the calculations reported here.  The rank-one
form is an explicit assumption about the apex rather than a consequence
of the derivative-rule construction.

The overall coupling scale $\Gamma_0$ is fixed once using an on-carbon
reference width.  We take
$\Gamma_c=0.5$~eV at a reference probe--carbon separation
$d_c=2.5$~\AA{} and propagate this width to the imaging height $z_P$
according to
\begin{equation}
\Gamma_{\rm ref}(z_P)
=
\Gamma_c
e^{-2\kappa_P(z_P-d_c)}.
\label{eq:probe_anchor}
\end{equation}
At the production imaging height $z_P=4.0$~\AA{}, this gives
\begin{equation}
\Gamma_{\rm ref}
\simeq
14.5~{\rm meV}.
\end{equation}
With the probe directly above a reference carbon atom, $\Gamma_0$ is
chosen such that the diagonal broadening of that carbon equals
$\Gamma_{\rm ref}$,
\begin{equation}
\Gamma_0
=
\frac{\Gamma_{\rm ref}}
{|v_i^{\rm ref}|^2}.
\end{equation}
The same value of $\Gamma_0$ is subsequently used at every lateral
probe position and for all junction geometries considered in the main
text.

\section{Direct Probe--Substrate Tunneling}
\label{sec:tdir_appendix}

The probe can also tunnel directly to the metallic substrate
without entering the molecular $\pi$ system. In the adatom
geometries, direct tip--adatom tunneling would involve the same
local Au contact that couples to the molecule and could
interfere with molecule-mediated transport. Resolving this
contribution requires a microscopic description of the
corresponding tunneling amplitudes, which is beyond the
reduced WKB model used here.

We instead approximate direct tunneling as a vacuum path to
the extended Au terrace. Since this model does not determine
the relative phase between direct and molecule-mediated
tunneling, we neglect their interference and treat the two
contributions as parallel channels,
\begin{equation}
\myT_{\rm tot}(E)
\simeq
\myT_\pi(E)
+
\myT_{\rm dir}(E).
\label{eq:Ttot_direct}
\end{equation}

The direct contribution is represented by a one-dimensional WKB
vacuum barrier,
\begin{equation}
\myT_{\rm dir}(E)
=
\exp\!\left[-2\kappa(E)d_{\rm vac}\right],
\label{eq:Tdir_WKB}
\end{equation}
with
\begin{equation}
\kappa(E)
=
\frac{\sqrt{2m_e(E_{\rm vac}-E)}}{\hbar}
=
0.5123
\sqrt{\frac{E_{\rm vac}-E}{\rm eV}}\,
\text{\AA}^{-1},
\label{eq:kappa_direct}
\end{equation}
where $E_{\rm vac}$ and $E$ are expressed on the same energy axis.

Equation~\eqref{eq:Tdir_WKB} is the direct transmission for one spin.
Because $\myT_\pi$ is summed over both spins, the direct term is also
summed over spin, giving $2\exp[-2\kappa(E)d_{\rm vac}]$, when the two are
added in Eq.~\eqref{eq:Ttot_direct}.  Conductances are given in units of
$G_0=2e^2/h$, so $G/G_0$ is half the thermally averaged spin-summed
transmission.
The effective vacuum width is
\begin{equation}
d_{\rm vac}
=
\max\!\left(z_{\rm gap}-z_c,0\right),
\qquad
z_c=2.0~\text{\AA},
\label{eq:dvac}
\end{equation}
where $z_{\rm gap}$ is the nuclear separation between the probe apex
and the outermost Au(111) terrace plane.  The short-range offset $z_c$
accounts phenomenologically for the finite extent of the electronic
density outside the Au nuclei.

For the geometries considered here,
\begin{equation}
z_{\rm gap}
=
z_P+h ,
\end{equation}
where $z_P$ is the probe height above the molecular plane and $h$ is
the molecular height above the terrace.  Thus the direct channel uses
the appropriate probe--terrace separation for each contact geometry
but is taken to be laterally uniform across a given raster.  This
choice represents tunneling to the extended Au terrace rather than to
the nearest substrate atom and prevents the direct background from
acquiring the molecular-scale structure of the localized contact.

The energy dependence of $\kappa(E)$ is retained throughout the
Onsager integration.  The direct channel therefore has a finite
thermopower rather than acting as an energy-independent conductance
offset.  Since the molecular and direct transmissions add in
Eq.~\eqref{eq:Ttot_direct}, their Onsager moments add separately,
\begin{equation}
{\cal L}^{(\nu)}_{\rm tot}
=
{\cal L}^{(\nu)}_\pi
+
{\cal L}^{(\nu)}_{\rm dir}.
\label{eq:L_direct}
\end{equation}
Consequently, the direct channel establishes a conductance floor and
pulls the measured thermopower toward its own value as the molecular
contribution becomes weak.

For the spatial maps, the Au work function, molecular alignment, and
vacuum barrier are evaluated at the physical operating point.  In the
alignment sweep of Fig.~1 of the main text, the molecular spectrum is
shifted relative to the fixed Au reservoir.  The direct vacuum barrier
is therefore held fixed rather than following the molecular alignment
coordinate.

The cutoff $z_c$ is an adopted short-range parameter rather than a
calibrated one, and its influence enters only through the direct
probe--substrate channel.  To assess this dependence, we recomputed
the total ethylene response for $z_c=1.5$, $2.0$, and
$2.5~\text{\AA}$ while holding the molecular transmission fixed.
Over the full calculated raster, the RMS A--B thermopower difference
is $0.299$, $0.295$, and $0.283~\mu{\rm V/K}$, respectively, showing
that the contrast between the two adatom geometries is essentially
insensitive to the cutoff.  By contrast, the RMS B--C difference
increases from $0.845$ to $1.972$ and $3.709~\mu{\rm V/K}$ as the
direct tunneling contribution is increased.  The A--B contrast is
therefore predominantly molecular, whereas the B--C contrast is
controlled principally by the relative weight of the direct
probe--substrate background.

The same separation is found for benzene.  Over the displayed region
of Fig.~3 in the main text, the RMS A--B thermopower difference increases
by about $16\%$, from $1.85$ to $1.93$ and $2.14~\mu{\rm V/K}$ as $z_c$ is varied
from $1.5$ to $2.0$ and $2.5~\text{\AA}$, whereas the corresponding
B--C difference increases from $0.35$ to $0.97$ and
$2.06~\mu{\rm V/K}$.  As the direct background is reduced, the B--C
contrast approaches the molecular-only value of
$0.127~\mu{\rm V/K}$, confirming that the larger total B--C contrast
arises primarily from direct-channel weighting.  The B--C
conductance-map correlation remains $0.999918$ throughout this
variation.

\providecommand*{\mcitethebibliography}{\thebibliography}
\csname @ifundefined\endcsname{endmcitethebibliography}
{\let\endmcitethebibliography\endthebibliography}{}